\pdfoutput=1
\documentclass[conference]{IEEEtran}
\IEEEoverridecommandlockouts
\usepackage{cite}
\usepackage{amsmath,amssymb}
\usepackage{graphicx}
\usepackage{xcolor}
\usepackage{colortbl}
\usepackage{booktabs}
\usepackage{textcomp}
\usepackage{capt-of}
\usepackage[hidelinks]{hyperref}
\hypersetup{pdftitle={Enabling DRAM- and Energy-Efficient Pipelined Self-Speculative Decoding of Looped Transformers on an Edge GPU}, pdfauthor={Stef Cuyckens, Robin Geens, Chao Fang, Marian Verhelst}}
\usepackage{framed}%
\newenvironment{obsbar}{\setlength{\OuterFrameSep}{1pt}\MakeFramed{\advance\hsize-\width\FrameRestore}}{\endMakeFramed}
\newcommand{\obs}[2]{\begin{obsbar}\noindent\textbf{Observation~#1:} #2\end{obsbar}}
\usepackage{pifont}%
\DeclareRobustCommand{\badge}[1]{\ding{\the\numexpr201+#1\relax}}%
\newcommand{\tbadge}[1]{\texorpdfstring{\nobreakspace\badge{#1}}{}}%

\newcommand{\nmAStorageRatioThirtyTwoK}{3.1}%
\newcommand{\nmEQatTokens}{5}%
\newcommand{\nmAWinStackMeanLoss}{1.7}%
\providecommand{\nmFFigCutQuestLow}{}\renewcommand{\nmFFigCutQuestLow}{15}%

\newcommand{\nmSModelsOuroTwoSixLoss}{0.1}%
\newcommand{\nmSModelsHuginnLoss}{0.2}%
\newcommand{\nmSModelsThinkLoss}{1.3}%

\providecommand{\nmQwUpLiQthree}{}\renewcommand{\nmQwUpLiQthree}{2}%
\providecommand{\nmQwUpAllQthree}{}\renewcommand{\nmQwUpAllQthree}{32}%

\newcommand{\nmSModelsOuroTwoSixEnergyThirtyTwoK}{3.5}%
\newcommand{\nmSModelsThinkEnergyThirtyTwoK}{2.0}%
\newcommand{\nmSModelsHuginnEnergyFourK}{3.1}%

\newcommand{\nmChKvShareThirtyTwoK}{89}
\newcommand{\nmChShCut}{2.6}
\newcommand{\nmChShCThirtyTwo}{1.04}
\newcommand{\nmChPipeCThirtyTwo}{3.3}

\newcommand{\nmFsLcThirtyTwoK}{2.1}
\newcommand{\nmFsLcFourK}{1.8}
\newcommand{\nmFsLcTpsThirtyTwoK}{1.9}
\newcommand{\nmFsLcTpsFourK}{1.7}
\newcommand{\nmByWOuroOneFour}{1.20}
\newcommand{\nmByWOuroTwoSix}{2.21}
\newcommand{\nmByWThink}{1.51}
\newcommand{\nmByWHuginn}{3.31}
\newcommand{\nmByKvLiHuginn}{4.64}
\newcommand{\nmByKvShHuginn}{0.28}
\newcommand{\nmByKvShareHuginn}{58}
\newcommand{\nmByKvLiOuroOneFourThirtyTwoK}{10.49}
\newcommand{\nmByKvShOuroOneFourThirtyTwoK}{2.66}
\newcommand{\nmByKvLiOuroTwoSixThirtyTwoK}{20.99}
\newcommand{\nmByKvShOuroTwoSixThirtyTwoK}{5.31}
\newcommand{\nmByKvShareOuroTwoSixThirtyTwoK}{90}
\newcommand{\nmByKvLiThinkThirtyTwoK}{10.49}
\newcommand{\nmByKvShThinkThirtyTwoK}{2.66}
\newcommand{\nmByKvShareThinkThirtyTwoK}{87}

\renewcommand{\nmAWinStackMeanLoss}{0.8}%
\newcommand{\nmAFsTrainTokens}{300}%
\newcommand{\nmAFsTrainGpuHours}{127}%
\newcommand{\nmAFsBeforeLoss}{2.0}%

\providecommand{\nmAlExitStepSave}{}\renewcommand{\nmAlExitStepSave}{10.5}%
\providecommand{\nmAlDraftsSaveFourK}{}\renewcommand{\nmAlDraftsSaveFourK}{20.1}%
\providecommand{\nmAlDraftsSaveThirtyTwoK}{}\renewcommand{\nmAlDraftsSaveThirtyTwoK}{11.7}%
\providecommand{\nmAlBwLow}{}\renewcommand{\nmAlBwLow}{81}%
\providecommand{\nmAlBwHigh}{}\renewcommand{\nmAlBwHigh}{88}%
\providecommand{\nmAlShJCut}{}\renewcommand{\nmAlShJCut}{2.5}%

\providecommand{\nmEnSpreadMax}{}\renewcommand{\nmEnSpreadMax}{1.8}%

\providecommand{\tabminus}{\ifdefined\textminus\textminus\else$-$\fi}%
\providecommand{\nmWinUntrMathShared}{}\renewcommand{\nmWinUntrMathShared}{67.4}%
\providecommand{\nmWinUntrMathPrompt}{}\renewcommand{\nmWinUntrMathPrompt}{39.2}%
\providecommand{\nmWinZeroFtLargest}{}\renewcommand{\nmWinZeroFtLargest}{6.1}%

\newcommand{\nmCapModelsMin}{2.4}%
\newcommand{\nmCapModelsMax}{3.1}%
\usepackage{xfp}
\newcommand{\nmByKvRatioOuro}{\fpeval{round(max(\nmByKvLiOuroOneFourThirtyTwoK/\nmByKvShOuroOneFourThirtyTwoK, \nmByKvLiOuroTwoSixThirtyTwoK/\nmByKvShOuroTwoSixThirtyTwoK, \nmByKvLiThinkThirtyTwoK/\nmByKvShThinkThirtyTwoK), 0)}}
\newcommand{\nmByKvRatioHuginn}{\fpeval{round(\nmByKvLiHuginn/\nmByKvShHuginn, 0)}}

\expandafter\def\csname figcrop@breakdown\endcsname{0.99324}
\expandafter\def\csname figcrop@bytes_time\endcsname{0.97415}
\expandafter\def\csname figcrop@eq1\endcsname{0.99372}
\expandafter\def\csname figcrop@fig1\endcsname{0.99227}
\expandafter\def\csname figcrop@kv_short\endcsname{0.96836}
\expandafter\def\csname figcrop@li\endcsname{0.94034}
\expandafter\def\csname figcrop@qwen\endcsname{0.97440}
\expandafter\def\csname figcrop@schedules\endcsname{0.96594}
\expandafter\def\csname figcrop@sharing\endcsname{0.98999}
\expandafter\def\csname figcrop@spec\endcsname{0.98534}
\expandafter\def\csname figcrop@techniques\endcsname{0.98068}
\expandafter\def\csname figcrop@thor_map\endcsname{0.99628}
\newlength{\figcropw}
\newcommand{\charfig}[2]{\IfFileExists{figs/#1.pdf}{\figcropw=#2\relax\ifcsname figcrop@#1\endcsname\figcropw=\csname figcrop@#1\endcsname\figcropw\fi\includegraphics[width=\figcropw]{figs/#1}}{\fbox{\parbox{#2}{\centering\small figchar/#1.pdf: being drawn}}}}%
\makeatletter%
\def\section{\@startsection{section}{1}{\z@}{0.6ex plus 0.2ex minus 0.1ex}{0.3ex plus 0.2ex}{\normalfont\normalsize\centering\scshape}}%
\def\subsection{\@startsection{subsection}{2}{\z@}{0.6ex plus 0.2ex minus 0.1ex}{0.3ex plus 0.2ex}{\normalfont\normalsize\itshape}}%
\makeatother

\makeatletter
\newcommand{\bodyendmarker}{\protected@write\@auxout{}{\string\gdef\string\bodyendpage{\thepage}}}
\makeatother

\title{Enabling DRAM- and Energy-Efficient Pipelined Self-Speculative Decoding of Looped Transformers on an Edge GPU}
\author{\IEEEauthorblockN{Stef Cuyckens, Robin Geens, Chao Fang\IEEEauthorrefmark{1}, Marian Verhelst}
\IEEEauthorblockA{MICAS, KU Leuven, Leuven, Belgium\\
Email: \{stef.cuyckens, robin.geens, chao.fang, marian.verhelst\}@esat.kuleuven.be}
\thanks{\IEEEauthorrefmark{1}Corresponding author.}
\thanks{This work has been submitted to the IEEE for possible publication. Copyright may be transferred without notice, after which this version may no longer be accessible.}}

\usepackage{etoolbox}\AtBeginEnvironment{itemize}{\setlength{\itemsep}{0pt}\setlength{\topsep}{1pt}\setlength{\parskip}{0pt}}
\begin{document}
\maketitle
\thispagestyle{plain}\pagestyle{plain}%

\begin{abstract}
Single-user large language model (LLM) decoding on edge devices is bottlenecked by small, expensive DRAM, as each token fetches all weights and key-value (KV) cache entries.
Looped transformers reach the reasoning accuracy of larger models with fewer weights by reusing one layer stack in loop iterations (LIs), which recent work pipelines as self-speculative decoding to fetch the weights once for several tokens in parallel.
Yet, each LI keeps a separate KV cache, and these caches cause most of the DRAM accesses beyond short contexts and overwhelm the DRAM storage.
To curb this, we propose (1)~a fine-tuning method that makes existing looped transformers work with one KV cache shared by all LIs.
We then adapt three existing techniques to this shared cache.
(2)~We combine fewer KV bits in early LIs with an early exit, as fewer bits save DRAM accesses only if tokens skip later LIs.
(3)~We fetch one selected subset of the KV cache for all LIs, not the union of per-LI subsets.
(4)~Our energy-aware speculation controller runs only the extra draft tokens that save more energy than they add.
On a Jetson AGX Thor at 32K context tokens, (1)~to~(4) reduce the energy per accepted token by $\nmSModelsThinkEnergyThirtyTwoK\times$ to $\nmSModelsOuroTwoSixEnergyThirtyTwoK\times$ and the DRAM capacity by $\nmCapModelsMin\times$ to $\nmCapModelsMax\times$ against the state-of-the-art LoopCache on four looped transformers.
They lose only \nmSModelsOuroTwoSixLoss\,\% to \nmSModelsThinkLoss\,\% mean accuracy on five reasoning and coding tasks against the original BF16 models.
We open-source our models and code.
\end{abstract}

\suppressfloats[t]
\begin{figure}[t]
\centering
\charfig{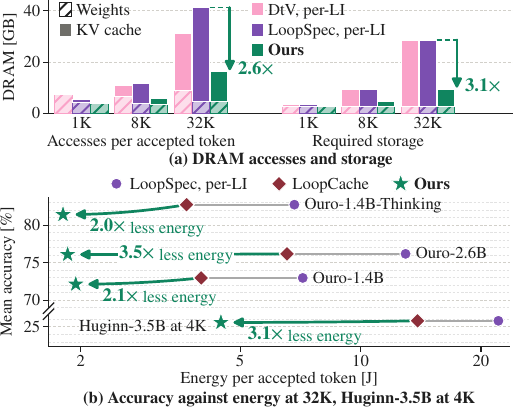}{\columnwidth}%
\caption{Our shared KV cache and techniques against draft-then-verify (DtV) and pipelined decoding (LoopSpec~\cite{LoopSpec}) with one KV cache per loop iteration (LI), and against LoopCache~\cite{LoopCache}, on a Jetson AGX Thor. (a)~DRAM accesses and storage for Ouro-1.4B~\cite{Ouro}. (b)~Accuracy against energy for three Ouro models~\cite{Ouro} at 32K and Huginn-3.5B~\cite{Huginn} at 4K.}\label{fig:overview}
\end{figure}

\section{Introduction}
\begin{figure}[t]
\centering
\charfig{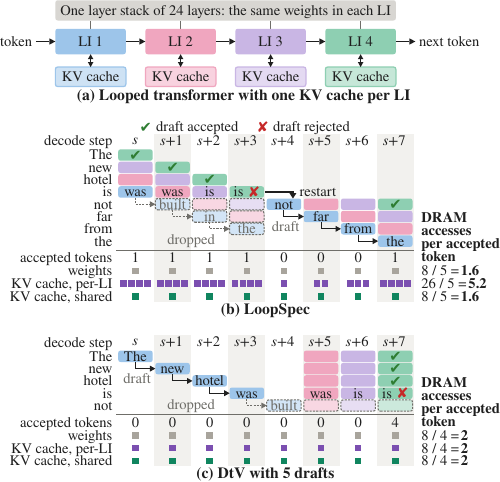}{\columnwidth}
\caption{A looped transformer with $R=4$ LIs, and the schedules and DRAM accesses of two decoding methods with one wrong draft. (a)~One KV cache per LI. (b)~Pipelined decoding (LoopSpec~\cite{LoopSpec}): the wrong draft restarts the pipeline. (c)~DtV: LIs 2 to 4 verify five drafts of the first LI.}
\label{fig:schedules}
\end{figure}

\looseness=-1 Beyond datacenters, LLMs are increasingly deployed on edge devices, such as phones~\cite{Exynos2400NPU,llmNPU} and robots~\cite{Hydra,EdgeReasoning}, where one device serves a single user, with limited batching opportunities~\cite{mzCache}. To generate each token, the device then fetches all model weights and key-value (KV) cache entries from DRAM, whose bandwidth limits the decoding speed and which takes most of the energy~\cite{MobileLLM}. The KV cache becomes the bottleneck at long contexts, as Fig.~\ref{fig:overview}(a) shows. The DRAM capacity also limits which models fit on the device, as the operating system and other applications share it~\cite{MobileLLM,mzCache}, and rising DRAM prices make a larger DRAM expensive~\cite{TrendForce1Q26}. Edge devices thus need LLMs that reach a given accuracy with less DRAM capacity and fewer DRAM accesses. A promising technique for this, being studied by major companies~\cite{Ouro,PLT,RRT,LatentThoughts,ELR,LoopScaling}, is the looped transformer, which reuses one layer stack in $R$ loop iterations (LIs) per token, as Fig.~\ref{fig:schedules}(a) shows. Ouro-1.4B~\cite{Ouro} from ByteDance, for example, runs 24 layers in $R=4$ LIs and reaches the accuracy of the non-looped Qwen3-4B~\cite{Qwen3} on reasoning tasks. Frontier LLMs also start to adopt looped transformers, such as the 750B-parameter GLM-5.4 from Z.ai~\cite{GLM54}.

\looseness=-1 Fewer stored weights, however, do not reduce the DRAM accesses by themselves. With autoregressive (AR) decoding, a looped transformer fetches its weights once per LI, and thus $R$ times per token. To fetch the weights once for $R$ tokens, recent work pipelines the LIs of consecutive tokens as self-speculative decoding~\cite{LoopSpec}, in which the early LIs draft tokens that the last LI verifies. Each decode step, one pass through the layer stack, then computes a different LI for each of $R$ consecutive tokens, as Fig.~\ref{fig:schedules}(b) shows. With this pipelined decoding, Ouro-1.4B needs less energy per accepted token than Qwen3-4B at short contexts, such as 1K context tokens, as Sec.~\ref{sec:traffic} shows. At these contexts, a looped transformer thus stores fewer weights and needs less energy than a non-looped LLM of similar accuracy.

\looseness=-1 At longer contexts, however, pipelined decoding shifts the DRAM bottleneck from the weights to the KV cache~\cite{WFD,LoopCache}. Most open-source looped transformer models still keep a separate KV cache for each LI~\cite{Ouro,PLT,LoopSpec,LoopCache}: a pipelined decode step fetches up to $R$ caches, and the DRAM stores all of them. Draft-then-verify (DtV) decoding, in contrast, fetches only one cache per decode step, and prior work thus finds it faster than pipelined decoding at long contexts~\cite{WFD,LoopCache}. One KV cache shared by all LIs would let a decode step fetch and store each KV cache entry only once. Without training, however, such sharing loses accuracy~\cite{ELR,Dory,HLA,LoopKV,LoopCache}, as shown for Ouro-1.4B in Table~\ref{tab:window}.

Even with a shared cache, the KV cache dominates the DRAM accesses at long contexts, as Fig.~\ref{fig:overview}(a) shows. To reduce these DRAM accesses per accepted token, prior work uses fewer bits per value~\cite{KIVI}, a selection of KV cache entries~\cite{KVSurvey}, and extra draft tokens, which let a decode step accept more tokens~\cite{Leviathan23}. Prior work on looped transformers applies these techniques with per-LI caches~\cite{ResidualQuant,RAMP,LoopSkim,CopyLoop,LoopFill}. With a shared cache, however, each fetched KV cache entry serves all LIs of a pipelined decode step, which changes the achievable savings of each technique and requires a careful analysis. In this paper, we therefore enable pipelined decoding with one shared KV cache on an edge GPU, and we analyze and adapt each technique for this cache. Our contributions are:
\begin{itemize}
\item[\badge{1}] \textbf{Fine-tuning for one shared KV cache:} We propose a short fine-tuning method that adapts a pretrained looped transformer to one shared KV cache for all LIs, without added weights. With this cache, Ouro-1.4B needs $\nmAStorageRatioThirtyTwoK\times$ less DRAM capacity at 32K than with the state of the art for pipelined decoding.
\item[\badge{2}] \textbf{Precision per LI with an early exit:} We show that, with a shared cache, fewer KV bits in the early LIs save DRAM accesses only in the pipelined decode steps without a token at the last LI. We therefore add an early exit that lets tokens skip later LIs, and this combination reduces the energy per decode step by \nmAlExitStepSave\,\% at 32K.
\item[\badge{3}] \textbf{A shared page selection:} We analyze two ways to select a subset of the shared KV cache and use one selection for all LIs instead of the union of per-LI selections. With 55\,\% of the pages of 16 tokens, this shared selection stays accurate and needs \nmFFigCutQuestLow\,\% fewer KV cache DRAM accesses at 32K than per-LI selections of the same size.
\item[\badge{4}] \textbf{An energy-aware speculation controller:} We show that, with a shared cache, extra draft tokens save less energy per avoided decode step, which makes a selective choice of these tokens more important. Our controller therefore runs only the extra draft tokens that save more energy than they add, which reduces the energy per accepted token by \nmAlDraftsSaveFourK\,\% at 4K.
\end{itemize}
\looseness=-1 We evaluate all techniques on an NVIDIA Jetson AGX Thor, in depth for Ouro-1.4B against the state-of-the-art LoopCache~\cite{LoopCache} and the non-looped Qwen3-4B~\cite{Qwen3}, and also for three other looped transformers. Together, our techniques reduce the energy per accepted token by $\nmSModelsThinkEnergyThirtyTwoK\times$ to $\nmSModelsOuroTwoSixEnergyThirtyTwoK\times$ and the DRAM capacity by $\nmCapModelsMin\times$ to $\nmCapModelsMax\times$ against LoopCache~\cite{LoopCache} on all four looped transformers. They lose only \nmSModelsOuroTwoSixLoss\,\% to \nmSModelsThinkLoss\,\% mean accuracy against the original BF16 models, as Fig.~\ref{fig:overview}(b) shows. We open-source our models and training data at \href{https://huggingface.co/Anonymous4953/looped-shared-kv}{\nolinkurl{huggingface.co/Anonymous4953/looped-shared-kv}} and our code at \href{https://anonymous.4open.science/r/looped-shared-kv-F549/}{\nolinkurl{anonymous.4open.science/r/looped-shared-kv-F549}}.

\section{Background}\label{sec:bg}
\subsection{Decoding Methods of Looped Transformers}
A looped transformer runs its layer stack in $R$ LIs per token, and each LI computes keys and values for each token and layer and thus keeps a separate KV cache~\cite{Ouro,LoopSpec,LoopCache}. Speculative decoding drafts tokens cheaply and verifies them in one pass of the full model, which keeps the output exact~\cite{Leviathan23}. Self-speculative decoding of a looped transformer drafts with the first LI, can propose other likely tokens with the middle LIs, and verifies with the last LI~\cite{LoopSpec,LoopFill}, much as LayerSkip drafts with the early layers of a non-looped LLM~\cite{LayerSkip}. A decode step, one pass through the layer stack, computes one LI for each of its tokens, as Fig.~\ref{fig:schedules}(b) and~(c) show. All tokens at the same LI in a decode step use the KV cache of that LI, which the decode step reads from DRAM once, whereas tokens at different LIs read separate caches.

AR decoding holds one token per decode step and runs it through the $R$ LIs in $R$ decode steps. DtV decoding~\cite{WFD,LoopCache} drafts $\gamma$ tokens with the first LI in $\gamma$ decode steps and then advances them together through the later LIs, one LI per decode step, and each of its decode steps thus reads one KV cache. DtV can also verify a draft tree, which holds several likely tokens, or proposals, for each draft position~\cite{EAGLE2,Sequoia}.

Pipelined decoding, which our figures label LoopSpec after the work that proposes it~\cite{LoopSpec}, holds the newest token at the first LI, the token before it at the second LI, and so on, and its last LI thus verifies one token per decode step. The prediction of the first LI for the newest token enters the first LI in the next decode step as the next draft token. After a wrong draft, the last LI drops all newer tokens, and the pipeline restarts at the corrected token. To avoid most restarts, LoopSpec~\cite{LoopSpec} also runs the prediction of the second LI as a second proposal whenever it differs from the draft of the first LI.

\subsection{Shared KV Caches}\label{sec:bgshared}
\looseness=-1 Non-looped LLMs share keys and values across layers to reduce the KV cache storage~\cite{CLA,YOCO,LCKV}, and looped transformers can share them across LIs. Huginn-3.5B shares one cache across its LIs without training, on short contexts~\cite{Huginn}. From NVIDIA, ELR and Dory1.0-4B let all LIs share the cache of the last LI without retraining, with a large accuracy loss on some datasets~\cite{ELR,Dory}. Both works use this cache only to reduce the KV cache storage and do not consider pipelined decoding: ELR decodes without speculation~\cite{ELR}, and Dory runs its self-speculative decoding with per-LI caches~\cite{Dory}. MoR and PLT train looped transformers with a shared cache from scratch: in MoR, all recursions attend to the keys and values of the first recursion~\cite{MoR}, and in PLT, all LIs attend to the cache of the first LI and keep their own entries only for a sliding window of the most recent tokens~\cite{PLT}. For pretrained looped transformers, MELT shares the cache with a learned gate~\cite{MELT}, and HLA adds 0.35B weights to Ouro-1.4B~\cite{HLA}. These two works, however, do not evaluate pipelined decoding and do not release their models.

\looseness=-1 For pipelined decoding, LoopCache~\cite{LoopCache}, the state of the art for long contexts, reduces the caches that a decode step reads: in all but two layers, a decode step reads only one cache, in a rotation. Because one cache serves all $R$ tokens of a decode step, $R-1$ of them attend to the cache of another LI, and LoopCache computes these drafts again with their per-LI caches to keep the output exact~\cite{LoopCache}. It thus keeps all $R$ caches. A shared cache would store one, but without training, the accuracy can break down: if all LIs of Ouro-1.4B reuse the cache of the last LI, its accuracy on the long-context benchmark RULER~\cite{RULER} at 16K context tokens drops from 71.4 to 4.1\,\%~\cite{LoopKV}, and with long outputs, this reuse loses up to 56.0\,\% accuracy~\cite{LoopKV}. LoopCache also states that this reuse degrades the accuracy~\cite{LoopCache}.

\section{Optimizing Pipelined Decoding with a Shared KV Cache}\label{sec:design}
\begin{figure}[t]%
\centering
\charfig{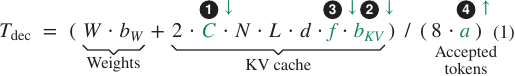}{\columnwidth}%
\refstepcounter{equation}\label{eq:reads}%
\caption{Eq.~(\ref{eq:reads}): the DRAM accesses per accepted token $T_{\mathrm{dec}}$ of a decode step, with the factor that each of our techniques~\badge{1} to~\badge{4} changes.}
\label{fig:eq}
\end{figure}

\begin{figure*}[t]
\centering
\charfig{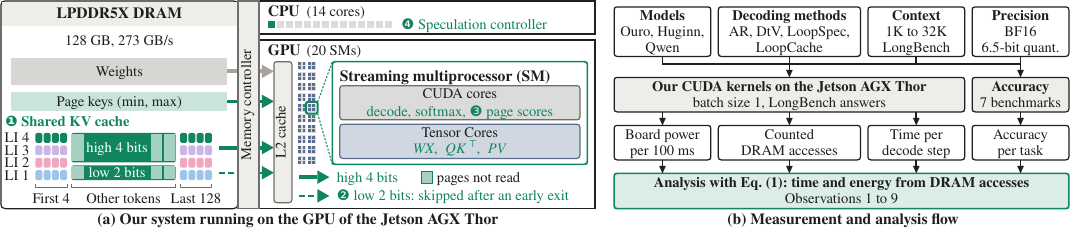}{\textwidth}
\caption{Overview of our measurement setup. (a)~Our system running on the GPU of the Jetson AGX Thor, its data, and the place where we apply each technique~\badge{1} to~\badge{4}. (b)~Flow from the Thor runs and the accuracy tests to the analysis with Eq.~(\ref{eq:reads}).}
\label{fig:thorstep}
\end{figure*}

We propose four techniques for pipelined decoding: a fine-tuning method that lets all LIs share one KV cache~\badge{1}, fewer KV bits in the early LIs with an early exit~\badge{2}, a shared selection of KV cache pages for all LIs~\badge{3}, and a speculation controller that runs only the extra draft tokens that save energy~\badge{4}. These techniques reduce the DRAM accesses per accepted token $T_{\mathrm{dec}}$ of pipelined decoding, which Eq.~(\ref{eq:reads}) in Fig.~\ref{fig:eq} gives: the weights and KV cache entries that a decode step fetches from DRAM, divided by the mean number $a$ of tokens that a decode step accepts. Here, $W$ is the number of weights, and $b_W$ the bits read per weight. For the KV cache, $C$ is the number of KV caches that a decode step reads, $N$ the number of context tokens, $L$ the number of layers, $d$ the number of key elements per token and layer, $f$ the fraction of the KV cache entries that the decode step reads, and $b_{KV}$ the bits read per element. Our techniques target four factors of Eq.~(\ref{eq:reads}): \badge{1} sets $C$ close to one, \badge{2} lowers $b_{KV}$, \badge{3} lowers $f$, and \badge{4} raises $a$. With the shared cache, one fetched KV cache entry serves all $R$ LIs of a pipelined decode step, and this sharing changes how each of the other three techniques can be applied. Fig.~\ref{fig:thorstep}(a) shows where we apply each technique on the GPU.

\subsection{Fine-Tuning for One Shared KV Cache\texorpdfstring{\tbadge{1}}{}}\label{sec:shared}
Fig.~\ref{fig:schedules} shows why pipelined decoding uniquely benefits from a shared cache~\badge{1}. As its last LI verifies a token in most decode steps, it outperforms DtV in the DRAM accesses of the weights: it fetches them 1.6 times per accepted token in Fig.~\ref{fig:schedules}(b), against 2 times for DtV in Fig.~\ref{fig:schedules}(c). Its $R$ tokens, however, sit at $R$ different LIs, and with per-LI caches, it fetches 5.2 caches per accepted token, against 2 for DtV. These caches dominate the DRAM accesses at long contexts, as Sec.~\ref{sec:traffic} shows. With the shared cache, all LIs use the keys and values of the last LI, the decode steps of Fig.~\ref{fig:schedules}(b) fetch 1.6 caches per accepted token, and the DRAM stores most KV cache entries once instead of $R$ times.
\obs{1}{A shared cache saves DRAM storage in every decoding method, but DRAM accesses only in pipelined decoding: an AR or DtV decode step holds its tokens at one LI and reads one cache with or without it, whereas a pipelined decode step reads up to $R$ per-LI caches without it.}

When all LIs use the KV cache of the last LI without training, however, the accuracy breaks down~\cite{LoopKV,LoopCache}, as Table~\ref{tab:window} confirms for Ouro-1.4B. To recover the accuracy without added weights, we propose to fine-tune all weights of the pretrained model by distillation from the original model at the outputs of all LIs, as the early LIs now draft tokens from the shared entries instead of from their own. To match a decode step, which reads the last-LI keys and values of the earlier tokens, we run every sequence twice in each training step: the first run computes the keys and values of the last LI, and the second run reads them as the shared entries.

Some token positions can be too sensitive for the sharing even after this fine-tuning, and in our method, the early LIs therefore keep per-LI entries for them. We identify two groups of candidate tokens: the first tokens of the prompt, which receive a large share of the attention~\cite{StreamingLLM,QuantizableTransformers,AttnSinkEmerges,GatedAttention}, and a window of the most recent tokens~\cite{PLT}, which keep exact entries in KIVI for quantization~\cite{KIVI} and in HLA for a compressed cache of Ouro-1.4B~\cite{HLA}. We test both groups in Sec.~\ref{sec:evshared} and select how many tokens of each group keep per-LI entries. All LIs read the last-LI entries of all other tokens, and $C$ thus stays close to one and approaches one as the context grows. Our techniques~\badge{2} and~\badge{3} also change the KV cache entries that the LIs use. To keep the accuracy from degrading when all four techniques run together, we apply the same fine-tuning with these changes in place.

\begin{figure}[t]
\centering
\charfig{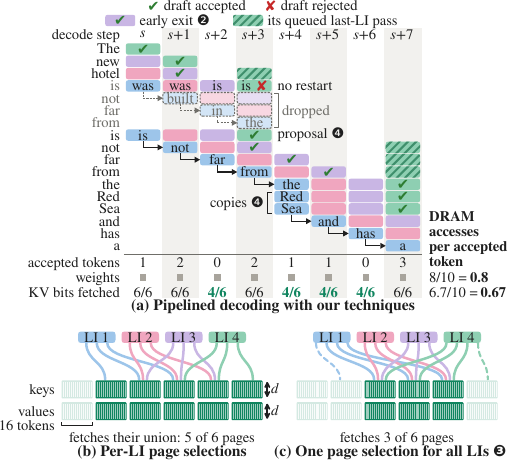}{3.45in}%
\caption{Our techniques with the shared KV cache. (a)~Early exits~\badge{2}, a proposal, and copies~\badge{4}. (b)~Per-LI page selections against (c)~one page selection for all LIs~\badge{3}.}
\label{fig:tech}
\end{figure}
\subsection{Precision per LI with an Early Exit\texorpdfstring{\tbadge{2}}{}}\label{sec:prec}
The early LIs are less sensitive to quantization than the last LIs~\cite{ResidualQuant,RAMP}, and we can thus apply fewer KV bits~\badge{2} to them. As all LIs use the same KV cache entries, we use nested codes, as in MatQuant~\cite{MatQuant}: the 4-bit code of a value is the highest 4 bits of its 6-bit code, and the 3-bit code is its highest 3 bits. We store the high bits apart from the low bits, as QuantSpec does for its 8-bit KV cache~\cite{QuantSpec}, so that an LI with fewer bits can fetch only the high bits, as Fig.~\ref{fig:thorstep}(a) shows. We name each setting by the KV bits of LIs 1 to 4, such as KV 4-4-4-6 for 4 bits in LIs 1 to 3 and 6 bits in LI~4.

Fewer bits in the early LIs save DRAM accesses in AR and DtV decoding, whose decode steps hold tokens at one LI. A pipelined decode step, in contrast, fetches each shared KV cache entry once for all its LIs: if a token reaches the last LI, which happens in every decode step except while the pipeline fills again after a restart, it fetches the 6-bit entries, and all its LIs use them at no extra DRAM accesses.
\obs{2}{With a shared cache, fewer bits in the early LIs save DRAM accesses only in the pipelined decode steps in which no token reaches the last LI.}
We therefore add an early exit, which lets a confident token skip the last LI, as early exits skip the last layers of non-looped LLMs~\cite{CALM,EELLM}. Ouro trains a gate that lets a token stop after fewer LIs, for adaptive computation, and it trains the output of each LI to predict the next token~\cite{Ouro}. Our early exit uses this training of each LI to let decode steps skip the 6-bit last LI and fetch only the high bits. A token that exits skips the check of the last LI and can thus change the output. Three measures keep the accuracy from breaking down. First, the sensitive tokens of Sec.~\ref{sec:shared} keep 6-bit entries in all LIs. Second, a token exits after LI~3 only when LIs 2 and 3 predict the same token~\cite{PABEE} and the top-1 probability of LI~3 is at least $\tau$~\cite{EELLM}. Third, we still compute the last-LI keys and values of each token that exits, as all LIs of the later tokens attend to them in the shared cache. We queue each such token and run its last LI in the next decode step in which another token reaches the last LI, as FREE~\cite{FREE} and EE-LLM~\cite{EELLM} compute the missing keys and values of skipped layers together with a later token. As this decode step already fetches the 6-bit entries, the queued token adds no DRAM accesses. Fig.~\ref{fig:tech}(a) shows early exits after LI~3 and their queued last-LI passes.

\subsection{Shared Page Selection for All LIs\texorpdfstring{\tbadge{3}}{}}\label{sec:compress}
To lower $f$ in Eq.~(\ref{eq:reads}), we apply KV selection~\badge{3} to the shared cache. The attention of each layer compares the query of a token with the keys of the context tokens and sums their values, weighted by the resulting attention scores~\cite{Transformer}. As a few context tokens contribute most of this sum~\cite{H2O}, KV selection fetches only the subset of the KV cache entries that likely have the highest scores. A recent survey identifies two kinds~\cite{KVSurvey}. Token eviction removes tokens with low attention scores from the cache for all later queries, as in H2O~\cite{H2O} and SnapKV~\cite{SnapKV}. Query-aware selection instead keeps all KV cache entries in DRAM and, in each layer, uses the query of each new token to choose the entries to fetch. Quest~\cite{Quest} stores the smallest and largest key elements of each page of 16 tokens, estimates from them the highest attention score in each page, and fetches only the pages with the highest estimates. HiKV~\cite{HiKV} fetches only the key channels, the elements with the same index in all keys, at which the query has its largest elements, and only the values of the tokens with the largest attention weights.

\looseness=-1 A pipelined decode step has $R$ queries per layer, one per LI, which all attend to the shared cache. As the LIs share this cache, we identify two ways to select its entries for these methods and analyze both. With per-LI selections, each LI selects entries with its own query and attends only to them, and the decode step fetches the union of the $R$ selections, which grows as their overlap shrinks. With one shared selection, the decode step selects the entries once for all LIs, from the summed scores of their queries, fetches only these entries, and every LI attends to all of them. Fig.~\ref{fig:tech}(b) and~(c) show both ways for pages of 16 tokens.
\obs{3}{With a shared cache, one KV cache subset selection for all LIs fetches fewer KV cache entries than per-LI selections of the same size whenever the LIs select different entries.}

\subsection{Energy-Aware Speculation Controller\texorpdfstring{\tbadge{4}}{}}\label{sec:ctrl}
\looseness=-1 A decode step can raise the number $a$ of accepted tokens further with extra draft tokens, which add compute but almost no DRAM accesses. Prior work on looped transformers does this in two ways, with per-LI caches: proposals~\cite{LoopSpec,LoopFill} and copies~\cite{LoopSkim,CopyLoop}. Proposals are other likely tokens that the LIs predict for a position in the pipeline. Each proposal enters the first LI in the next decode step and then advances by one LI per decode step, like a draft. If the last LI rejects a draft and predicts a proposal for the same position, the pipeline continues with this proposal and avoids a restart. Copies extend a draft with tokens from the context or from earlier decode steps~\cite{LLMA,SuffixDecoding,TokenRecycling}, so that the last LI can accept several tokens of one draft. In Fig.~\ref{fig:tech}(a), the proposal ``is'' avoids a restart. As the prompt contains ``from the Red Sea'', the copies ``Red Sea'' extend the draft ``the'', and the last LI accepts all three tokens.

\looseness=-1 We group the proposals into drafting sets: the drafting set LI-$k$ top-$n$ adds the $n$ most probable next tokens of LI~$k$ as proposals. A set pays off only if the energy of the decode steps that it saves exceeds the compute energy of its tokens. When the last LI rejects a draft and predicts a proposal of the set, the pipeline avoids a restart and saves up to $R-1$ decode steps, in which it would fill again from the first LI. The energy of these decode steps comes mostly from DRAM accesses, and with the shared cache, each fetches fewer KV cache entries than with per-LI caches.
\obs{4}{The fewer DRAM accesses a decode step needs, the less energy a saved decode step saves and the fewer extra draft tokens pay off, as each of them adds the same compute energy.}
\looseness=-1 Our energy-aware speculation controller~\badge{4} therefore runs only the drafting sets that pay off, together with the copies. Its choice is static. Offline, it tests the sets one by one on recorded LongBench drafts~\cite{LongBench} and selects a set only if the set saves more energy than it adds on top of the sets selected before it.

\section{Methodology}\label{sec:method}
To compare the decoding methods and our techniques fairly, we run all of them on the same edge GPU with a batch size of 1, and we measure the accuracy and the energy of each model, with and without our techniques. We analyze and optimize Ouro-1.4B~\cite{Ouro}, a looped transformer that matches the non-looped Qwen3-4B~\cite{Qwen3} on reasoning tasks. To show that our fine-tuning and our techniques also apply to other open-source looped transformers, we apply them to Ouro-2.6B, Ouro-1.4B-Thinking~\cite{Ouro}, and Huginn-3.5B~\cite{Huginn} in Sec.~\ref{sec:others}.
\subsection{Edge GPU and Our CUDA Kernels}
All measurements run on an NVIDIA Jetson AGX Thor, an edge SoC whose Blackwell GPU and CPU share 128\,GB of LPDDR5X DRAM with a peak bandwidth of 273\,GB/s~\cite{JetsonThor,Hydra}. To keep the time and power stable between runs, we use the MAXN power mode~\cite{JetsonThorPower} and fix the GPU clock at its maximum of 1575\,MHz. We implement every decoding method of Sec.~\ref{sec:bg} with our CUDA kernels on the GPU and run our speculation controller on the CPU, as Fig.~\ref{fig:thorstep}(a) shows. Fig.~\ref{fig:thorstep}(b) shows our measurement and analysis flow.

\subsection{6.5-Bit Format and Fine-Tuning}\label{sec:methtrain}
We use a 6.5-bit format for the weights and the KV cache entries. Each weight is a 6-bit code, and as in the k-quant formats of llama.cpp~\cite{kquants}, scales and minima per group of 32 and of 256 weights add 0.5 bits per weight. The keys and values use 6-bit codes with one FP8 scale per 16 values and thus also take 6.5 bits per value. The inputs of the weight matrices use FP8~\cite{FP8Formats}, the attention queries INT8, and the language-model (LM) head 16 bits.

We first fine-tune all weights of the original model in BF16 for the shared cache~\badge{1}. We train on public corpora of web text, math, code, long documents, and chat~\cite{FineWeb,MegaMath,OpenCoder,ProLong,SmolLM2} and on answers of the original model to training questions, and to keep the test problems out of the training data, we remove each sequence that shares 13 consecutive words with a test problem, as GPT-3 does~\cite{GPT3}. We then quantize the weights of each model, original or shared-KV, with GPTQ~\cite{GPTQ} and apply quantization-aware training on \nmEQatTokens{}M tokens, with the BF16 model as the teacher and, for the shared-KV model, with the same two runs per sequence as in Sec.~\ref{sec:shared}. On the Thor, this 6.5-bit shared-KV model reaches a GSM8K~\cite{GSM8K} accuracy within 0.1\,\% of that in our accuracy evaluation on H200 GPUs. For the final model of Sec.~\ref{sec:all}, we merge both steps instead: we fine-tune the GPTQ-quantized original model once with our techniques~\badge{1} to~\badge{3} in place, for \nmAFsTrainTokens{}M tokens in \nmAFsTrainGpuHours{} H200 GPU hours, against 320M tokens in 720 H100 GPU hours for MELT~\cite{MELT}.

\subsection{Time, Energy, and Accuracy}
The time, energy, and throughput of all decoding methods come from the decode phase of the same LongBench prompts~\cite{LongBench}, as in HiKV, LoopKV, and LoopCache~\cite{HiKV,LoopKV,LoopCache}.
\looseness=-1 As in MLPerf Power~\cite{MLPerfPower}, each run repeats these prompts in a loop. We run the loop for at least 30\,s, and we report the mean of at least three runs. As in Hydra~\cite{Hydra}, we read the power monitors of the board~\cite{JetsonThorPower} every 100\,ms. The throughput is the number of accepted tokens divided by the duration of the run. The energy per accepted token is the mean power at the board input, including the idle power of 28.4\,W, divided by the throughput. This energy varies by at most \nmEnSpreadMax\,\% between the runs.

\begin{figure}[t]
\centering
\charfig{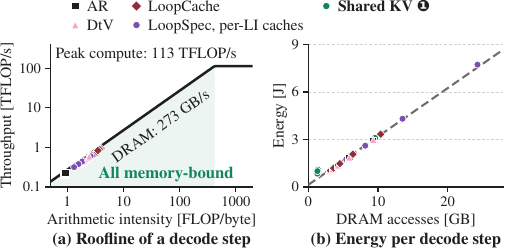}{\columnwidth}%
\caption{Bottleneck and energy of the decode steps of all decoding methods for Ouro-1.4B at 1K to 32K. (a)~Roofline of the Thor. (b)~Energy against DRAM accesses.}
\label{fig:bytestime}
\end{figure}

As expected for decoding on edge devices~\cite{MobileLLM} and for looped transformers~\cite{WFD}, our measurements confirm the premise of Eq.~(\ref{eq:reads}) that the DRAM accesses set the time and the energy of a decode step. Every decode step is memory-bound in the roofline plot~\cite{Roofline} of Fig.~\ref{fig:bytestime}(a) and reads DRAM at \nmAlBwLow{} to \nmAlBwHigh\,\% of the peak bandwidth. In Fig.~\ref{fig:bytestime}(b), the energy of each decode step grows linearly with its DRAM accesses.

\looseness=-1 We evaluate the accuracy of each technique with greedy decoding on GSM8K~\cite{GSM8K}, MATH-500~\cite{MATH,MATH500}, HumanEval+ and MBPP+~\cite{EvalPlus}, and BBH~\cite{BBH}, five reasoning and coding tasks, and on 11 tasks of RULER~\cite{RULER} and 16 tasks of LongBench~\cite{LongBench} at 4K to 32K context tokens. The original BF16 model scores higher on RULER at 16K than the 71.4\,\% that LoopKV~\cite{LoopKV} reports, because we leave out its two QA tasks. We give each accuracy change as the absolute difference in \% against the original BF16 model. Like the quality targets of MLPerf Inference~\cite{MLPerf}, we limit the mean accuracy drop of each single technique on these five tasks to 1.5\,\%, so that the fine-tuning with our techniques~\badge{1} to~\badge{3} in place can recover most of the accuracy. In the tables, we mark a task in red if its accuracy drops by more than 2.5\,\%. We use this larger limit for a single task, as its accuracy can change in larger steps, e.g., by 0.6\,\% per HumanEval+ problem.

\section{Evaluation}\label{sec:eval}
\begin{figure*}[t]
\centering
\charfig{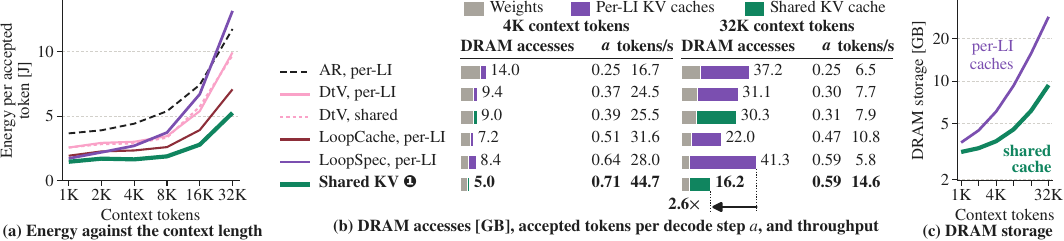}{\textwidth}%
\caption{Comparison of decoding methods with per-LI caches and with the shared cache, for Ouro-1.4B~\cite{Ouro} in BF16. (a)~Inference energy per accepted token for different context lengths. (b)~DRAM accesses per accepted token of the weights and the KV caches. (c)~DRAM storage of the weights and the KV caches.}
\label{fig:sharing}
\end{figure*}
\subsection{DRAM Bottleneck with Per-LI Caches}\label{sec:traffic}
\looseness=-1 Prior work reports a DRAM bottleneck of the per-LI KV caches for pipelined decoding~\cite{WFD,LoopCache}, and we test whether it also occurs on the Thor. Fig.~\ref{fig:sharing} compares AR, DtV, and pipelined decoding of the original Ouro-1.4B with per-LI caches. In Fig.~\ref{fig:sharing}(a), pipelined decoding~\cite{LoopSpec} with per-LI caches needs the least energy per accepted token of these three methods up to 4K context tokens, but from 8K on, it needs more than DtV. Fig.~\ref{fig:sharing}(b) shows the cause, namely that pipelined decoding needs fewer DRAM accesses per accepted token than DtV for the weights, but more for the KV cache. A pipelined decode step reads the weights once for up to $R$ tokens, but it also reads up to $R$ per-LI caches, which cause \nmChKvShareThirtyTwoK\,\% of its DRAM accesses at 32K.

\begin{figure}[tb]
\centering
\charfig{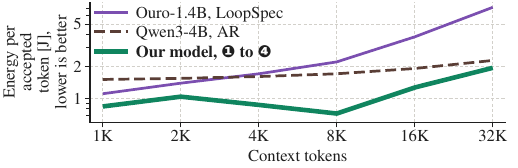}{\columnwidth}
\caption{Looped against non-looped LLMs as the context grows: Ouro-1.4B with LoopSpec~\cite{LoopSpec} and with our techniques~\badge{1} to~\badge{4} against Qwen3-4B~\cite{Qwen3}, all with 6.5-bit quantization.}
\label{fig:qwen}
\end{figure}

Fig.~\ref{fig:qwen} shows that these DRAM accesses limit the energy advantage of Ouro-1.4B~\cite{Ouro} over Qwen3-4B~\cite{Qwen3}. Ouro-1.4B needs fewer DRAM accesses for its weights, but each of its per-LI caches stores more KV cache entries per token than Qwen3-4B. Without our techniques, it thus needs less energy per accepted token than Qwen3-4B only up to \nmQwUpLiQthree{}K.

\subsection{Shared KV Cache\texorpdfstring{\tbadge{1}}{}}\label{sec:evshared}
\begin{table}[t]
\caption{Accuracy change of Ouro-1.4B with one shared KV cache and per-LI KV cache entries for the first and last tokens. Red marks a drop above 2.5\,\% on a task or 1.5\,\% on the mean, green a smaller change, and bold our setting.}
\label{tab:window}
\centering\scriptsize%

\providecommand{\tabminus}{\ifdefined\textminus\textminus\else$-$\fi}%
\setlength{\tabcolsep}{2.0pt}%
\begin{tabular}{@{}ccrrrrr!{\hspace{4pt}}rr@{}}
\toprule
 \multicolumn{2}{c}{\textbf{Per-LI entries}} & \multicolumn{7}{c}{\textbf{Reasoning and coding tasks}} \\
\cmidrule(r){1-2}\cmidrule(l){3-9}
 \textbf{First} & \textbf{Last} & \textbf{GSM} & \textbf{MATH} & \textbf{HE+} & \textbf{MBPP+} & \textbf{BBH} & \textbf{Mean} & \textbf{Max.\ drop} \\
\midrule
\multicolumn{2}{@{}l}{Original} & 78.5 & 71.6 & 67.1 & 76.7 & 71.0 & 73.0 & \\
\midrule
\multicolumn{9}{@{}l}{\emph{Without training}} \\
0 & 0 & \cellcolor{red!12}\tabminus{}78.3 & \cellcolor{red!12}\tabminus{}67.4 & \cellcolor{red!12}\tabminus{}67.1 & \cellcolor{red!12}\tabminus{}76.7 & \cellcolor{red!12}\tabminus{}70.1 & \cellcolor{red!12}\tabminus{}71.9 & \cellcolor{red!12}78.3 \\
Prompt & 0 & \cellcolor{red!12}\tabminus{}11.2 & \cellcolor{red!12}\tabminus{}39.2 & \cellcolor{red!12}\tabminus{}28.0 & \cellcolor{red!12}\tabminus{}12.4 & \cellcolor{red!12}\tabminus{}10.4 & \cellcolor{red!12}\tabminus{}20.3 & \cellcolor{red!12}39.2 \\
\midrule
\multicolumn{9}{@{}l}{\emph{After our fine-tuning}} \\
0 & 0 & \cellcolor{red!12}\tabminus{}5.5 & \cellcolor{red!12}\tabminus{}2.6 & \cellcolor{red!12}\tabminus{}3.0 & \cellcolor{red!12}\tabminus{}6.1 & \cellcolor{red!12}\tabminus{}5.2 & \cellcolor{red!12}\tabminus{}4.5 & \cellcolor{red!12}6.1 \\
0 & 16 & \cellcolor{red!12}\tabminus{}3.4 & \cellcolor{red!12}\tabminus{}2.6 & \cellcolor{green!15}+0.6 & \cellcolor{red!12}\tabminus{}2.6 & \cellcolor{red!12}\tabminus{}3.8 & \cellcolor{red!12}\tabminus{}2.4 & \cellcolor{red!12}3.8 \\
0 & 64 & \cellcolor{green!15}\tabminus{}1.7 & \cellcolor{green!15}+1.6 & \cellcolor{green!15}+0.6 & \cellcolor{red!12}\tabminus{}2.9 & \cellcolor{red!12}\tabminus{}3.0 & \cellcolor{green!15}\tabminus{}1.1 & \cellcolor{red!12}3.0 \\
0 & 128 & \cellcolor{green!15}\tabminus{}0.5 & \cellcolor{green!15}+1.4 & \cellcolor{green!15}\tabminus{}0.6 & \cellcolor{red!12}\tabminus{}2.9 & \cellcolor{green!15}\tabminus{}1.6 & \cellcolor{green!15}\tabminus{}0.9 & \cellcolor{red!12}2.9 \\
4 & 64 & \cellcolor{green!15}\tabminus{}1.6 & \cellcolor{green!15}+1.4 & \cellcolor{green!15}+1.8 & \cellcolor{red!12}\tabminus{}3.2 & \cellcolor{green!15}\tabminus{}2.5 & \cellcolor{green!15}\tabminus{}0.8 & \cellcolor{red!12}3.2 \\
\textbf{4} & \textbf{128} & \cellcolor{green!15}\textbf{\tabminus{}1.5} & \cellcolor{green!15}\textbf{\tabminus{}1.2} & \cellcolor{green!15}\textbf{+1.8} & \cellcolor{green!15}\textbf{\tabminus{}1.3} & \cellcolor{green!15}\textbf{\tabminus{}1.6} & \cellcolor{green!15}\textbf{\tabminus{}0.8} & \cellcolor{green!15}\textbf{1.6} \\
4 & 512 & \cellcolor{green!15}\tabminus{}0.2 & \cellcolor{green!15}+0.6 & \cellcolor{green!15}+1.2 & \cellcolor{green!15}\tabminus{}2.1 & \cellcolor{green!15}\tabminus{}0.9 & \cellcolor{green!15}\tabminus{}0.3 & \cellcolor{green!15}2.1 \\
\bottomrule
\end{tabular}

\end{table}
To quantify the impact of one KV cache shared by all LIs~\badge{1} on the task accuracy and to find how many tokens need per-LI entries, we compare the shared cache with the original Ouro-1.4B in Table~\ref{tab:window}. Without training, the accuracy breaks down with the shared cache: Ouro-1.4B loses \nmWinUntrMathShared\,\% on MATH-500, and even if all prompt tokens keep their per-LI entries, it still loses \nmWinUntrMathPrompt\,\%. For this setting, the Ouro paper reports a loss of only 2.0\,\%~\cite{Ouro}, but LoopKV measures, like us, a large loss when all generated tokens reuse the last-LI entries~\cite{LoopKV}. After our fine-tuning without per-LI entries, Ouro-1.4B still loses \nmWinZeroFtLargest\,\% on MBPP+~\cite{EvalPlus}. We curb the accuracy loss with per-LI entries for the first and the most recent tokens, and both groups are needed, as Table~\ref{tab:window} shows. We choose the first 4 and the 128 most recent tokens, the smallest setting that keeps every task within 2.5\,\% of the original BF16 model.
\begin{table}[t]
\caption{Accuracy change of 6.5-bit quantization, our shared-KV model, and our fine-tuning with per-LI caches, against the original BF16 Ouro-1.4B~\cite{Ouro}. Colors and bold as in Table~\ref{tab:window}.}
\label{tab:model}
\centering\scriptsize%

\providecommand{\tabminus}{\ifdefined\textminus\textminus\else$-$\fi}%
\setlength{\tabcolsep}{1.65pt}%
\begin{tabular}{@{}lccccc!{\hspace{3pt}}cccc@{}}
\toprule
 & \multicolumn{6}{c}{\textbf{Reasoning and coding tasks}} & \multicolumn{2}{c}{\textbf{RULER}} & \textbf{Long} \\
\cmidrule(lr){2-7}\cmidrule(lr){8-9}
 & \textbf{GSM} & \textbf{MATH} & \textbf{HE+} & \textbf{MBPP+} & \textbf{BBH} & \textbf{Mean} & \textbf{16K} & \textbf{32K} & \textbf{Bench} \\
\midrule
\multicolumn{10}{@{}l}{\emph{Original Ouro-1.4B}} \\
BF16 & 78.5 & 71.6 & 67.1 & 76.7 & 71.0 & 73.0 & 80.3 & 61.2 & 25.1 \\
6.5-bit quant. & \cellcolor{green!15}\tabminus{}1.4 & \cellcolor{green!15}+0.2 & \cellcolor{green!15}+2.4 & \cellcolor{green!15}\tabminus{}1.9 & \cellcolor{green!15}\tabminus{}0.4 & \cellcolor{green!15}\tabminus{}0.2 & \cellcolor{red!12}\tabminus{}4.1 & \cellcolor{green!15}\tabminus{}1.7 & \cellcolor{green!15}+0.0 \\
\midrule
\multicolumn{10}{@{}l}{\emph{Our shared-KV model}} \\
BF16 & \cellcolor{green!15}\tabminus{}1.5 & \cellcolor{green!15}\tabminus{}1.2 & \cellcolor{green!15}+1.8 & \cellcolor{green!15}\tabminus{}1.3 & \cellcolor{green!15}\tabminus{}1.6 & \cellcolor{green!15}\tabminus{}0.8 & \cellcolor{green!15}\tabminus{}0.1 & \cellcolor{green!15}+5.5 & \cellcolor{green!15}+2.0 \\
\textbf{6.5-bit quant.} & \cellcolor{green!15}\textbf{\tabminus{}1.7} & \cellcolor{green!15}\textbf{\tabminus{}0.6} & \cellcolor{green!15}\textbf{+2.4} & \cellcolor{red!12}\textbf{\tabminus{}3.2} & \cellcolor{green!15}\textbf{\tabminus{}2.5} & \cellcolor{green!15}\textbf{\tabminus{}1.1} & \cellcolor{green!15}\textbf{\tabminus{}1.3} & \cellcolor{green!15}\textbf{+5.0} & \cellcolor{green!15}\textbf{+1.0} \\
\midrule
\multicolumn{10}{@{}l}{\emph{Our fine-tuning with per-LI caches}} \\
BF16 & \cellcolor{green!15}\tabminus{}0.5 & \cellcolor{green!15}+0.4 & \cellcolor{green!15}\tabminus{}0.6 & \cellcolor{green!15}\tabminus{}0.3 & \cellcolor{green!15}\tabminus{}1.2 & \cellcolor{green!15}\tabminus{}0.4 & \cellcolor{green!15}\tabminus{}0.3 & \cellcolor{green!15}+2.2 & \cellcolor{green!15}+2.1 \\
\bottomrule
\end{tabular}

\end{table}
Table~\ref{tab:model} tests this setting on long contexts and with quantization, and its last row, a control setting with the same fine-tuning and per-LI caches, separates the effect of our fine-tuning from that of the sharing. After our fine-tuning, the sharing itself loses little accuracy: about half of the small mean drop also occurs in the control setting, and on RULER at 32K and on LongBench, both settings gain accuracy. With 6.5-bit quantization, the mean drop of the shared-KV model stays within our limit.

With the shared cache, a pipelined decode step reads the KV cache entries of \nmChShCThirtyTwo{} caches on average at 32K, against \nmChPipeCThirtyTwo{} with per-LI caches, which reduces its DRAM accesses per accepted token by $\nmChShCut\times$ in Fig.~\ref{fig:sharing}(b) and its energy per accepted token by $\nmAlShJCut\times$, and improves throughput similarly. As pipelined decoding also accepts the most tokens per decode step, it then needs the least energy per accepted token of all methods at every context length in Fig.~\ref{fig:sharing}(a). For DtV, which reads one cache per decode step, the shared cache saves almost no DRAM accesses, as Observation~1 predicts.

Against LoopCache~\cite{LoopCache}, our shared cache saves both DRAM storage and energy, as Fig.~\ref{fig:sharing}(c) and~(a) show. LoopCache~\cite{LoopCache} stores all $R$ caches, whose DRAM storage grows about $R$ times as fast with the context as that of our shared cache in Fig.~\ref{fig:sharing}(c). With the weights, which both store once, LoopCache~\cite{LoopCache} needs $\nmAStorageRatioThirtyTwoK\times$ as much DRAM as our model at 32K. Pipelined decoding with our shared cache also needs less energy per accepted token than LoopCache~\cite{LoopCache} at every context length in Fig.~\ref{fig:sharing}(a), as it accepts more tokens per decode step and LoopCache still reads all $R$ caches in its first two layers.
\obs{5}{By identifying the token positions that are too sensitive for the sharing, our fine-tuning lets all LIs of Ouro-1.4B share one KV cache, and pipelined decoding then outperforms the state-of-the-art decoding methods in energy per accepted token and in DRAM storage.}

\subsection{Precision per LI with an Early Exit\texorpdfstring{\tbadge{2}}{}}\label{sec:evprec}
\begin{figure}[t]
\centering
\charfig{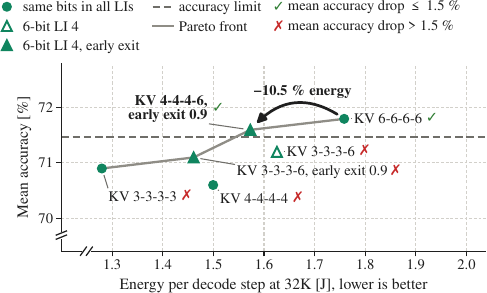}{\columnwidth}
\caption{Comparison of KV cache quantization settings per LI for the shared-KV Ouro-1.4B, with and without the early exit.}
\label{fig:li}
\end{figure}
\looseness=-1 Fig.~\ref{fig:li} compares the settings of the KV bits per LI~\badge{2} for our shared-KV model by their mean accuracy and their energy per decode step, to find the setting that saves the most energy within our accuracy limit. We measure the accuracy of each setting after its own quantization-aware training, as in Sec.~\ref{sec:methtrain}. Without the early exit, KV 3-3-3-6 loses most of the saving of KV 3-3-3-3, as Observation~2 predicts. With the early exit, fewer KV bits save energy, and both settings with the early exit lie on the Pareto front. We set the threshold $\tau$ of the early exit to 0.9: KV 4-4-4-6 with the early exit is then the only setting with fewer bits within our limit, and it saves \nmAlExitStepSave\,\% energy per decode step compared to KV 6-6-6-6. KV 4-4-4-4 needs less energy than this setting, as it never fetches 6-bit entries, but it lies below the Pareto front, as KV 3-3-3-6 with the early exit needs even less energy and loses less accuracy.
\obs{6}{Our early exit, with its three measures that keep the accuracy from breaking down, lets the precision per LI save energy, and for Ouro-1.4B, the settings with the early exit lie on the Pareto front of accuracy and energy.}

\subsection{Shared Page Selection for All LIs\texorpdfstring{\tbadge{3}}{}}\label{sec:evsel}
\begin{figure}[t]
\centering
\charfig{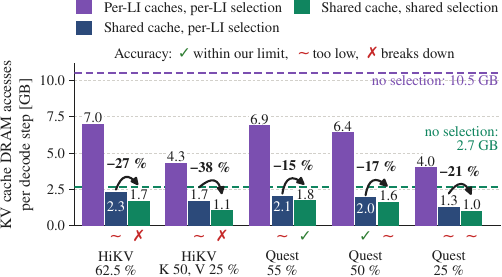}{\columnwidth}
\caption{Comparison of per-LI and shared KV selections with HiKV~\cite{HiKV} and Quest~\cite{Quest}, for a pipelined decode step of Ouro-1.4B with 6.5-bit quantization at 32K context tokens.}
\label{fig:kv}
\end{figure}

\begin{table}[t]
\caption{Accuracy change of token eviction and query-aware KV selection for our shared-KV Ouro-1.4B with 6.5-bit quantization. Colors and bold as in Table~\ref{tab:window}.}
\label{tab:kv}
\centering\scriptsize

\definecolor{kvorig}{HTML}{EB6834}\definecolor{kvpls}{HTML}{7B52AB}\definecolor{kvsh}{HTML}{2A78D6}%
\providecommand{\tabminus}{\ifdefined\textminus\textminus\else$-$\fi}%
\setlength{\tabcolsep}{1.15pt}%
\begin{tabular}{@{}llrrrrrrrr@{}}
\toprule
 & & \multicolumn{6}{c}{\textbf{Reasoning and coding tasks}} & \multicolumn{2}{c}{\textbf{RULER}} \\
\cmidrule(lr){3-8}\cmidrule(l){9-10}
 \textbf{Baseline} & & \textbf{GSM} & \textbf{MATH} & \textbf{HE+} & \textbf{MBPP+} & \textbf{BBH} & \textbf{Mean} & \textbf{16K} & \textbf{32K} \\
\midrule
\multicolumn{2}{@{}l}{Original Ouro-1.4B, BF16} & 78.5 & 71.6 & 67.1 & 76.7 & 71.0 & 73.0 & 80.3 & 61.2 \\
\midrule
\multicolumn{10}{@{}l}{\textbf{Method}} \\
\multicolumn{10}{@{}l}{\emph{Token eviction: one selection for the shared cache}} \\
H2O~\cite{H2O}, 50\,\% & \textcolor{kvsh}{shared} & \cellcolor{red!12}\tabminus{}12.8 & \cellcolor{red!12}\tabminus{}4.8 & \cellcolor{red!12}\tabminus{}17.7 & \cellcolor{green!15}\tabminus{}2.1 & \cellcolor{red!12}\tabminus{}8.2 & \cellcolor{red!12}\tabminus{}9.1 & \cellcolor{red!12}\tabminus{}49.9 & \cellcolor{red!12}\tabminus{}35.5 \\
SnapKV~\cite{SnapKV}, 50\,\% & \textcolor{kvsh}{shared} & \cellcolor{green!15}\tabminus{}1.2 & \cellcolor{green!15}+0.8 & \cellcolor{red!12}\tabminus{}13.4 & \cellcolor{red!12}\tabminus{}3.7 & \cellcolor{red!12}\tabminus{}20.1 & \cellcolor{red!12}\tabminus{}7.5 & \cellcolor{red!12}\tabminus{}14.7 & \cellcolor{red!12}\tabminus{}4.9 \\
\midrule
\multicolumn{10}{@{}l}{\emph{Query-aware selection}} \\
HiKV~\cite{HiKV}, 62.5\,\% & \textcolor{kvpls}{per LI} & \cellcolor{red!12}\tabminus{}3.0 & \cellcolor{green!15}\tabminus{}0.4 & \cellcolor{green!15}+0.0 & \cellcolor{red!12}\tabminus{}4.2 & \cellcolor{red!12}\tabminus{}3.8 & \cellcolor{red!12}\tabminus{}2.3 & \cellcolor{green!15}\tabminus{}1.8 & \cellcolor{green!15}+5.5 \\
 & \textcolor{kvsh}{shared} & \cellcolor{red!12}\tabminus{}47.3 & \cellcolor{red!12}\tabminus{}58.8 & \cellcolor{red!12}\tabminus{}45.1 & \cellcolor{red!12}\tabminus{}43.7 & \cellcolor{red!12}\tabminus{}48.9 & \cellcolor{red!12}\tabminus{}48.8 & \cellcolor{red!12}\tabminus{}21.9 & \cellcolor{red!12}\tabminus{}11.2 \\
HiKV, K\,50, V\,25\,\% & \textcolor{kvpls}{per LI} & \cellcolor{red!12}\tabminus{}4.1 & \cellcolor{red!12}\tabminus{}7.0 & \cellcolor{green!15}+0.0 & \cellcolor{red!12}\tabminus{}4.0 & \cellcolor{red!12}\tabminus{}9.3 & \cellcolor{red!12}\tabminus{}4.9 & \cellcolor{green!15}\tabminus{}0.9 & \cellcolor{green!15}+4.9 \\
 & \textcolor{kvsh}{shared} & \cellcolor{red!12}\tabminus{}74.7 & \cellcolor{red!12}\tabminus{}68.8 & \cellcolor{red!12}\tabminus{}65.2 & \cellcolor{red!12}\tabminus{}73.8 & \cellcolor{red!12}\tabminus{}68.0 & \cellcolor{red!12}\tabminus{}70.1 & \cellcolor{red!12}\tabminus{}45.9 & \cellcolor{red!12}\tabminus{}31.4 \\
Quest pages~\cite{Quest}, 55\,\% & \textcolor{kvpls}{per LI} & \cellcolor{green!15}\tabminus{}2.1 & \cellcolor{green!15}\tabminus{}1.2 & \cellcolor{green!15}\tabminus{}1.8 & \cellcolor{red!12}\tabminus{}2.6 & \cellcolor{green!15}\tabminus{}2.5 & \cellcolor{red!12}\tabminus{}2.1 & \cellcolor{green!15}\tabminus{}1.3 & \cellcolor{green!15}+5.6 \\
 & \textcolor{kvsh}{\textbf{shared}} & \cellcolor{green!15}\textbf{\tabminus{}1.7} & \cellcolor{green!15}\textbf{+1.4} & \cellcolor{green!15}\textbf{+0.6} & \cellcolor{red!12}\textbf{\tabminus{}3.4} & \cellcolor{red!12}\textbf{\tabminus{}2.9} & \cellcolor{green!15}\textbf{\tabminus{}1.2} & \cellcolor{green!15}\textbf{\tabminus{}1.3} & \cellcolor{green!15}\textbf{+4.8} \\
Quest pages, 50\,\% & \textcolor{kvpls}{per LI} & \cellcolor{green!15}\tabminus{}2.4 & \cellcolor{green!15}+1.4 & \cellcolor{green!15}+0.0 & \cellcolor{red!12}\tabminus{}2.9 & \cellcolor{red!12}\tabminus{}3.0 & \cellcolor{green!15}\tabminus{}1.4 & \cellcolor{green!15}\tabminus{}0.8 & \cellcolor{green!15}+5.3 \\
 & \textcolor{kvsh}{shared} & \cellcolor{green!15}\tabminus{}1.9 & \cellcolor{green!15}+0.4 & \cellcolor{green!15}\tabminus{}1.8 & \cellcolor{green!15}\tabminus{}2.4 & \cellcolor{red!12}\tabminus{}3.3 & \cellcolor{red!12}\tabminus{}1.8 & \cellcolor{green!15}\tabminus{}0.8 & \cellcolor{green!15}+4.5 \\
Quest pages, 25\,\% & \textcolor{kvpls}{per LI} & \cellcolor{green!15}\tabminus{}2.0 & \cellcolor{green!15}\tabminus{}1.8 & \cellcolor{green!15}\tabminus{}0.6 & \cellcolor{green!15}\tabminus{}2.4 & \cellcolor{red!12}\tabminus{}2.6 & \cellcolor{red!12}\tabminus{}1.9 & \cellcolor{green!15}\tabminus{}0.8 & \cellcolor{green!15}+5.1 \\
 & \textcolor{kvsh}{shared} & \cellcolor{green!15}\tabminus{}0.5 & \cellcolor{green!15}\tabminus{}1.4 & \cellcolor{green!15}\tabminus{}2.4 & \cellcolor{red!12}\tabminus{}2.6 & \cellcolor{red!12}\tabminus{}4.9 & \cellcolor{red!12}\tabminus{}2.4 & \cellcolor{red!12}\tabminus{}4.2 & \cellcolor{green!15}+2.0 \\
\bottomrule
\end{tabular}

\end{table}
\looseness=1 KV selection~\badge{3} reduces the DRAM accesses of the KV cache further, but not every selection method keeps the accuracy with the shared cache. Table~\ref{tab:kv} tests token eviction and query-aware selection on our shared-KV Ouro-1.4B with 6.5-bit quantization, and Fig.~\ref{fig:kv} shows what each selection fetches per decode step at 32K, with marks for the accuracy of our model in Table~\ref{tab:kv}. Token eviction loses too much accuracy, most on RULER and BBH in Table~\ref{tab:kv}, even when it keeps half of the prompt tokens, more than the 20\,\% that H2O keeps in its main evaluation~\cite{H2O}, as it removes tokens that a later query may need. HiKV channels~\cite{HiKV} hold parts of the tokens, and they fail with the shared cache. With per-LI selections, the LIs select different channels, whose union covers almost the whole cache in Fig.~\ref{fig:kv}. With one selection for all LIs, the accuracy breaks down in Table~\ref{tab:kv} and Fig.~\ref{fig:kv}, as every LI then computes the scores of all tokens from the same channels.

Quest pages~\cite{Quest}, in contrast, hold whole tokens and keep their exact scores, as Loki does~\cite{Loki}. Per-LI selections fetch the larger union of their selections and thus typically keep a higher accuracy than a shared selection of the same method and size in Table~\ref{tab:kv}. With half or more of the pages, however, a shared selection loses about as much accuracy as per-LI selections, and it fetches less than their union in Fig.~\ref{fig:kv}: the fewer pages each LI selects, the less the selections overlap, and the more a shared selection saves. A shared selection stays within our limit with 55\,\% of the pages, but not with 50\,\%, as Table~\ref{tab:kv} shows. We therefore select 55\,\% of the pages once per decode step for all LIs, by summing the page estimates of the $R$ queries of the previous decode step.
\obs{7}{When all LIs share one KV cache subset selection, the accuracy is more sensitive to a query-aware selection of parts of the tokens than to a selection of whole tokens: for Ouro-1.4B, the accuracy breaks down with the key channels of HiKV~\cite{HiKV}, but not with the pages of Quest~\cite{Quest}.}

\subsection{Energy-Aware Speculation Controller\texorpdfstring{\tbadge{4}}{}}\label{sec:evctrl}
\begin{figure*}[t]
\centering
\charfig{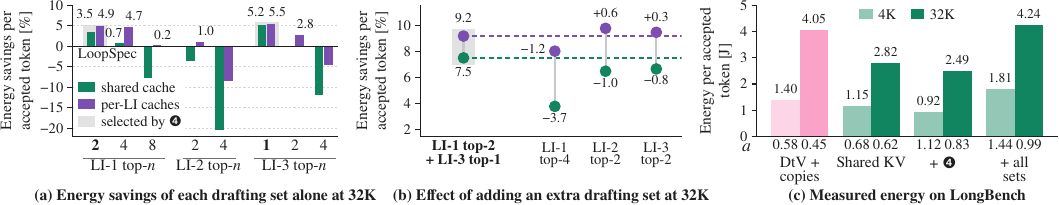}{\textwidth}
\caption{Energy savings of the drafting sets of our speculation controller~\badge{4} for Ouro-1.4B. (a)~Each drafting set alone, with the selected sets shaded, and (b)~effect of adding an extra drafting set to the selected sets, at 32K context tokens. (c)~Measured energy per accepted token of our shared-KV model without and with the selected sets~\badge{4} or all sets of~(a), against DtV with copies.}
\label{fig:spec}
\end{figure*}
\looseness=1 As a decode step with the shared cache fetches one KV cache instead of four, the compute energy of the extra draft tokens is a larger part of its energy than with per-LI caches. The shared cache thus lowers the energy saving of every drafting set in Fig.~\ref{fig:spec}(a), and more sets add energy instead of saving it than with per-LI caches, as Observation~4 predicts. Our controller~\badge{4} selects the two sets with substantial savings, at both 4K and 32K: LI-3 top-1 and LI-1 top-2. As the draft is LI-1 top-1 and LoopSpec~\cite{LoopSpec} already adds LI-2 top-1, the drafting sets of LI~1 and LI~2 start at top-2. LoopSpec~\cite{LoopSpec} does not use the prediction of LI~3 as a proposal, so the drafting sets of LI~3 start at top-1. With the shared cache, each further drafting set adds energy on top of the selected sets in Fig.~\ref{fig:spec}(b), even LI-1 top-4, which saves energy alone, as the proposals of two sets can avoid the same restart.

Together with the copies, the selected drafting sets lower the energy per accepted token of our shared-KV model by \nmAlDraftsSaveFourK\,\% at 4K and by \nmAlDraftsSaveThirtyTwoK\,\% at 32K in Fig.~\ref{fig:spec}(c), whereas all sets of Fig.~\ref{fig:spec}(a) raise it, although our shared-KV model then accepts the most tokens per decode step. DtV can verify the extra draft tokens as a draft tree instead~\cite{EAGLE2,Sequoia}, so we run it with the same copies and its fastest Sequoia tree~\cite{Sequoia}, which gives the most accepted tokens of all trees of the same size. Against this strong baseline, our shared-KV model with our controller~\badge{4} needs over a third less energy per accepted token at both context lengths in Fig.~\ref{fig:spec}(c), as it accepts almost twice as many tokens per decode step.

\subsection{Comparison with the State of the Art}\label{sec:all}
\begin{figure}[tb]
\centering
\charfig{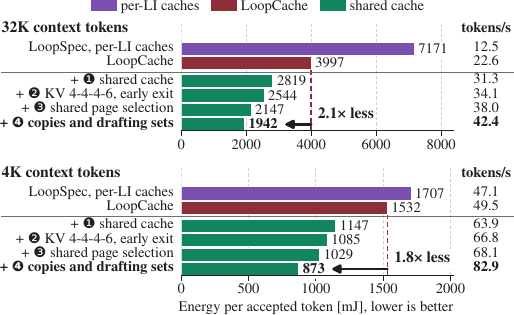}{\columnwidth}
\caption{Energy and throughput as our techniques~\badge{1} to~\badge{4} are added one at a time to LoopSpec~\cite{LoopSpec} with per-LI caches, against LoopCache~\cite{LoopCache}, for Ouro-1.4B with 6.5-bit quantization.}
\label{fig:breakdown}
\end{figure}

\looseness=-1 We add our techniques~\badge{1} to~\badge{4} one at a time to LoopSpec~\cite{LoopSpec} with per-LI caches in Fig.~\ref{fig:breakdown}, to test how they combine and to compare our model with the state of the art. For all bars, we decode the same LongBench prompts, with the original model for the per-LI caches, our shared-KV model for~\badge{1}, and our final model from~\badge{2} on. We implement LoopCache~\cite{LoopCache} as its paper describes and run it with the same model, kernels, and prompts as LoopSpec~\cite{LoopSpec} with per-LI caches, so only the decoding method differs.

\looseness=-1 Together, our techniques need less energy and less DRAM capacity than LoopCache~\cite{LoopCache}, at a higher throughput and close to the accuracy of the original BF16 model. Our model needs $\nmFsLcThirtyTwoK\times$ less energy per accepted token than LoopCache~\cite{LoopCache} at 32K and $\nmFsLcFourK\times$ less at 4K, and it reaches $\nmFsLcTpsThirtyTwoK\times$ and $\nmFsLcTpsFourK\times$ the throughput of LoopCache, as Fig.~\ref{fig:breakdown} shows. With the shared cache alone, our model already needs less energy than LoopCache~\cite{LoopCache}, because it accepts more tokens per decode step and LoopCache still reads all $R$ caches in its first two layers, as Sec.~\ref{sec:evshared} shows. Our shared cache also needs $\nmAStorageRatioThirtyTwoK\times$ less DRAM capacity than LoopCache~\cite{LoopCache} at 32K, as Fig.~\ref{fig:sharing}(c) shows. After the two training steps of Sec.~\ref{sec:methtrain}, the shared cache, KV 4-4-4-6 with the early exit, and the shared selection of 55\,\% of the pages together lose \nmAFsBeforeLoss\,\% mean accuracy against the original BF16 model. One fine-tuning of the GPTQ-quantized original model with our techniques~\badge{1} to~\badge{3} in place reduces this loss to \nmAWinStackMeanLoss\,\%, as Table~\ref{tab:models} shows.

With our techniques, Ouro-1.4B~\cite{Ouro} needs less energy per accepted token than Qwen3-4B~\cite{Qwen3} up to \nmQwUpAllQthree{}K context tokens, instead of \nmQwUpLiQthree{}K without them, as Fig.~\ref{fig:qwen} shows. Although a decode step needs more energy at longer contexts, the energy per accepted token of our model falls from 2K to 8K. This drop comes from more copy opportunities and more predictability (early exit) in the LongBench prompts of these context lengths.
\obs{8}{For Ouro-1.4B, our techniques need less energy and less DRAM capacity than LoopCache~\cite{LoopCache}, and they reduce the energy per accepted token more at long contexts, where the KV cache dominates the DRAM accesses. With our techniques, the looped transformer thus needs less energy than a non-looped LLM of similar accuracy up to \nmQwUpAllQthree{}K instead of \nmQwUpLiQthree{}K context tokens.}

\subsection{Other Looped Transformers}\label{sec:others}
Beyond Ouro-1.4B, we test whether our techniques carry over to three other looped transformers, which have more layers, an increased thinking ability, or more LIs, as Table~\ref{tab:models} shows. We fine-tune Ouro-2.6B and Ouro-1.4B-Thinking~\cite{Ouro} like our final model. For Ouro-1.4B-Thinking~\cite{Ouro}, we use 8-bit weights. We evaluate Huginn-3.5B~\cite{Huginn} with a shared cache at 4K, its maximum context length, without fine-tuning. For its precision per LI, we treat its 32 LIs as 4 groups of 8, with 4-bit KV cache entries in LIs 1 to 24 and the early exit after LI~24.
\begin{table}[t]
\caption{DRAM accesses of one decode step, energy, and accuracy of our techniques~\badge{1} to~\badge{4} for three Ouro models~\cite{Ouro} at 32K context tokens, and for Huginn-3.5B~\cite{Huginn} at 4K.}
\label{tab:models}
\centering\scriptsize
\setlength{\tabcolsep}{1pt}%
\begin{tabular}{@{}lccccccc@{}}
\toprule
 & & & \multicolumn{3}{c}{\textbf{DRAM accesses [GB]}} & \multicolumn{2}{c}{\textbf{Ours}~\badge{1}\textbf{ to}~\badge{4}\textbf{ against}} \\
\cmidrule(lr){4-6}\cmidrule(l){7-8}
 & & & & \multicolumn{2}{c}{\textbf{KV cache}} & \textbf{LoopCache} & \textbf{BF16} \\
\cmidrule(lr){5-6}
\textbf{Model} & $\boldsymbol{R}$ & \textbf{Layers} & \textbf{Weights} & \textbf{Per-LI} & \textbf{Shared}~\badge{1} & \textbf{Less energy} & \textbf{Accuracy [\%]} \\
\midrule
Ouro-1.4B & 4 & 24 & \nmByWOuroOneFour & \nmByKvLiOuroOneFourThirtyTwoK & \nmByKvShOuroOneFourThirtyTwoK & \textbf{\nmFsLcThirtyTwoK$\times$} & \textminus\nmAWinStackMeanLoss \\
Ouro-2.6B & 4 & 48 & \nmByWOuroTwoSix & \nmByKvLiOuroTwoSixThirtyTwoK & \nmByKvShOuroTwoSixThirtyTwoK & \textbf{\nmSModelsOuroTwoSixEnergyThirtyTwoK$\times$} & \textminus\nmSModelsOuroTwoSixLoss \\
Ouro-1.4B-Thinking & 4 & 24 & \nmByWThink & \nmByKvLiThinkThirtyTwoK & \nmByKvShThinkThirtyTwoK & \textbf{\nmSModelsThinkEnergyThirtyTwoK$\times$} & \textminus\nmSModelsThinkLoss \\
Huginn-3.5B & 32 & 4 & \nmByWHuginn & \nmByKvLiHuginn & \nmByKvShHuginn & \textbf{\nmSModelsHuginnEnergyFourK$\times$} & \textminus\nmSModelsHuginnLoss \\
\bottomrule
\end{tabular}
\end{table}
At 32K, the per-LI caches cause \nmByKvShareThinkThirtyTwoK{} to \nmByKvShareOuroTwoSixThirtyTwoK\,\% of the DRAM accesses of a decode step in the three Ouro models~\cite{Ouro}, and \nmByKvShareHuginn\,\% in Huginn-3.5B~\cite{Huginn} at 4K. The shared cache~\badge{1} alone reduces the KV cache DRAM accesses by about $\nmByKvRatioOuro\times$ in the Ouro models and by $\nmByKvRatioHuginn\times$ in Huginn-3.5B~\cite{Huginn} with its 32 LIs, as Table~\ref{tab:models} shows. With all four techniques, each model needs $\nmSModelsThinkEnergyThirtyTwoK\times$ to $\nmSModelsOuroTwoSixEnergyThirtyTwoK\times$ less energy and $\nmCapModelsMin\times$ to $\nmCapModelsMax\times$ less DRAM capacity than with LoopCache~\cite{LoopCache}, at a small loss of mean accuracy.
\obs{9}{Our techniques also need far less energy and DRAM capacity than LoopCache~\cite{LoopCache} in looped transformers with more layers, an increased thinking ability, or more LIs, at a small loss of mean accuracy against the original BF16 models. Huginn-3.5B~\cite{Huginn} loses almost no accuracy even without fine-tuning.}

\section{Conclusion}
\looseness=1 Pipelined self-speculative decoding lets all $R$ loop iterations (LIs) of a looped transformer use the weights that a decode step fetches once, but with per-LI KV caches, these caches cause most of the DRAM accesses at long contexts. Our fine-tuning method for one shared KV cache adds no weights and needs far fewer GPU hours than MELT~\cite{MELT}. It reduces the DRAM accesses per accepted token of pipelined decoding by $\nmChShCut\times$ at 32K, and with it, our model needs $\nmAStorageRatioThirtyTwoK\times$ less DRAM capacity than LoopCache~\cite{LoopCache}. We analyze how the shared cache changes three standard techniques and adapt each technique accordingly: precision per LI with an early exit, a shared page selection, and an energy-aware speculation controller. The precision per LI with an early exit reduces the energy per decode step by \nmAlExitStepSave\,\% at 32K. A shared selection of 55\,\% of the pages keeps the mean accuracy within 1.5\,\% of the original BF16 model and needs \nmFFigCutQuestLow\,\% fewer KV cache DRAM accesses at 32K than per-LI selections of the same size. Our controller reduces the energy per accepted token by \nmAlDraftsSaveFourK\,\% at 4K. Together, and after the fine-tuning, all four reduce the energy per accepted token by $\nmFsLcThirtyTwoK\times$ at 32K and $\nmFsLcFourK\times$ at 4K against LoopCache~\cite{LoopCache} and lose only \nmAWinStackMeanLoss\,\% mean accuracy against the original BF16 model.

\section*{Acknowledgment}
This project has been partly funded by the European Research Council (ERC) under grant agreement No.~101088865, the Research Foundation Flanders (FWO) under grant No.~1S37125N, the Flanders AI Research Program, and long-term structural Methusalem funding by the Flemish Government.
The resources and services used in this work were provided by the VSC (Flemish Supercomputer Center), funded by the Research Foundation - Flanders (FWO) and the Flemish Government.
We acknowledge NVIDIA Corporation for awarding GPU hardware through its Academic Grant Program.
AI tools, including Claude Opus 5.5 (Anthropic), drafted the text, code, and figures, and the authors directed the work
and approved all content.
Gemini 4 Hydrogen (Google) helped to improve the clarity of the writing.
\makeatletter\bodyendmarker\makeatother

\bibliographystyle{IEEEtran}
\bibliography{references,extra}
\end{document}